\documentclass[10pt]{article}
\usepackage[T1]{fontenc}
\usepackage[utf8]{inputenc}
\usepackage[english]{babel}
\usepackage{amsmath,amssymb,amsthm,graphicx,booktabs,array}
\usepackage[numbers,sort&compress]{natbib}

\usepackage{indentfirst}

\usepackage[margin=25mm]{geometry}
\usepackage[hidelinks]{hyperref}
\newcommand{\ket}[1]{\lvert #1\rangle}
\newcommand{\bra}[1]{\langle #1\rvert}
\newcommand{\proj}[1]{\ket{#1}\bra{#1}}
\newcommand{\id}{\mathbb{I}}

\newcommand{\diag}{\operatorname{diag}}
\newcommand{\sourcefigure}[2]{%
  \IfFileExists{#2}{\includegraphics[width=#1]{#2}}{%
    \fbox{\parbox[c][28mm][c]{\dimexpr#1-2\fboxsep-2\fboxrule\relax}{%
      \centering\scriptsize Original figure file:\\[3pt]\texttt{\detokenize{#2}}}}}}
\title{Construction of Higher-Dimensional Phase Flip and Dit-Phase
Flip Channels}
\author{Yu-Xin Wu, Yuan-Hong Tao\thanks{Corresponding author: Yuan-Hong Tao, E-mail: taoyuanhong12@126.com}, Peng-Fei Ma, Ying-Huan Zhou, Yi-Wen Liu\\
\small School of Science, Zhejiang University of Science and Technology, Hangzhou 310023, China}
\date{}
\begin{document}
\maketitle
\begin{abstract}
We develop higher-dimensional extensions of the qubit phase flip and bit-phase flip channels. The construction proceeds from the two-dimensional Pauli operations to explicit qutrit models and then to arbitrary qudit dimension. At the qutrit stage, three extension prescriptions are compared: retaining a unitary action on selected levels, using the diagonal and antisymmetric generators of the special unitary group, and assigning roots of unity together with cyclic shifts. These prescriptions give three phase flip families and three dit-phase flip families. A common Kraus formulation establishes trace preservation and the allowed parameter ranges, while reduction to the qubit channels provides a consistency check. Selected bipartite inputs and Negativity illustrate the different entanglement responses without treating a single diagnostic as a complete classification of channels. The resulting formulation presents the low-to-high-dimensional extension of both noise channels within one construction scheme.
\end{abstract}

\section{Introduction}\label{sec:introduction}

The phase flip and bit-phase flip channels \cite{Nielsen-QIT} are elementary models of qubit noise, defined through the Pauli Z and Y operations. Extending them to multilevel systems requires more than increasing the size of their matrices. A qubit operator can be characterized by its unitary action, its role as a generator of \(\mathrm{SU}(d)\), or its phase and permutation structure. These descriptions agree in dimension two but can yield different channels when additional basis states are introduced. The question addressed here is how to carry the two qubit noise models into higher dimensions while specifying which of these properties is retained.

Qudit systems can reduce the resources needed for quantum computing operations and support more efficient algorithmic implementations \cite{extending_frontier_qutrits,efficient_toffoli,qudits_faster_algo}. The associated extension of noise models is therefore relevant alongside the development of higher-dimensional gates and circuits \cite{Di2013,Pavlidis2021}. Standard treatments of quantum computation provide the qubit channel framework \cite{Nielsen-QIT,Nakahara-QC}, and circuit realizations of Pauli noise offer a complementary implementation viewpoint \cite{electronics13020439}.

The study of qutrit noise has already established several useful examples. Phase flip, trit flip and trit-phase flip processes have been examined through entanglement and quantum correlations \cite{ramzan2011effect,wei2013geometric,doustimotlagh2015quantum}. Weyl-based models have been used to analyze fidelity and coherence \cite{Qudit_states_in_noisy_quantum_channels}, and remote state preparation illustrates the operational consequences of choosing different qutrit channels \cite{jiang2024joint}. The generalized Pauli construction of Patera and Zassenhaus \cite{Patera1988} and the generalized Gell-Mann and Weyl operator bases \cite{Bertlmann_2008,Weyl1928} provide algebraic ingredients for such extensions.

Our starting point is the distinction between extension prescriptions emphasized by G\'omez and Albrecht for qudit flip channels \cite{gomez2024flipping}. Their work supplies the construction framework on which the present phase flip and dit-phase flip counterparts are based. We examine both noise channels together at each dimensional stage. Their alternatives first separate for qutrits, after which the same three prescriptions determine their arbitrary-dimensional forms.

We consider three extension schemes. The first retains the unitary action of the corresponding Pauli operation. The second uses diagonal or antisymmetric generators together with complementary Kraus operators that ensure trace preservation. The third assigns roots of unity as diagonal phase factors and combines these phase operations with cyclic shifts to construct dit-phase flip channels. These schemes yield three families of phase flip channels and three families of dit-phase flip channels, the latter extending the qubit bit-phase flip model to higher dimensions.

Section~\ref{sec:qubit} fixes the two-dimensional starting point and the channel requirements. Section~\ref{sec:qutrit} develops the three prescriptions for qutrits, pairing the phase flip and dit-phase flip constructions throughout. Section~\ref{sec:qudit} extends them to arbitrary dimension, states their parameter restrictions and checks the qubit limit. Section~\ref{sec:entanglement} gives selected entanglement examples as illustrations of the constructed models. Compact action formulas are collected in Appendix~\ref{app:actions}.

\section{The qubit starting point and extension requirements}\label{sec:qubit}

In the computational basis, the two Pauli operations are
\begin{equation}\label{eq:qubit-gates}
 Z=\begin{pmatrix}1&0\\0&-1\end{pmatrix},\qquad
 Y=\begin{pmatrix}0&-\mathrm{i}\\\mathrm{i}&0\end{pmatrix}.
\end{equation}
A phase flip changes the relative sign of the basis amplitudes without exchanging them. A bit-phase flip exchanges the two basis states and introduces the phases carried by the off-diagonal entries of $Y$. Their stochastic channels share the form
\begin{equation}\label{eq:unitary-channel}
 \Phi_{U,p}(\rho)=(1-p)\rho+pU\rho U^\dagger,
 \qquad U=Z\text{ or }Y,\quad 0\leq p\leq1.
\end{equation}
For either gate, the Kraus pair is $\{\sqrt{1-p}\,\id_2,\sqrt p\,U\}$.

The same prescription works in any dimension when the extended operator is unitary. If the extension instead uses a Hermitian generator $G$ that is not unitary, the identity branch must be replaced. We use
\begin{equation}\label{eq:generator-channel}
 \widetilde\Phi_{G,p}(\rho)=T_G\rho T_G+pG\rho G,
 \qquad T_G=(\id_d-pG^2)^{1/2},
\end{equation}
where the positive square root is chosen and $p\geq0$ obeys $p\lVert G\rVert_\infty^2\leq1$. Completeness follows from
\begin{equation}\label{eq:completeness}
 T_G^\dagger T_G+pG^\dagger G=\id_d.
\end{equation}
Both prescriptions are therefore completely positive and trace preserving in their respective parameter domains \cite{Nielsen-QIT}.

We impose three requirements on the higher-dimensional formulations: their operators must specify the phase or combined flip--phase action; their Kraus operators must satisfy completeness; and their two-dimensional limits must reproduce Eq.~\eqref{eq:unitary-channel}, up to irrelevant global phases. The qutrit case below shows why retaining different features of the same qubit operation produces different valid constructions.

\section{Qutrit constructions: where the extension prescriptions separate}\label{sec:qutrit}

The qutrit is the simplest setting beyond the qubit subspace. It therefore allows the extensions of $Z$ and $Y$ to be compared before introducing arbitrary dimensions. Within each prescription, we present the phase flip construction and trit-phase flip counterpart together.

\subsection{Preserving the unitary action}

In the basis \(\{\ket{0},\ket{1},\ket{2}\}\), a direct extension of the sign change of Z reverses one basis vector:
\begin{equation}\label{eq:qutrit-sign}
 D_0=\diag(-1,1,1),\quad D_1=\diag(1,-1,1),\quad
 D_2=\diag(1,1,-1).
\end{equation}
Each operator is unitary and defines a phase flip channel $\Phi_{D_j,p_j}$ using Eq.~\eqref{eq:unitary-channel}. The operation changes the coherences involving the selected level but does not permute the populations.

For a bit-phase flip extension, embed the $Y$ block into a selected basis pair and act as the identity on the remaining level. For example,
\begin{equation}\label{eq:qutrit-pair}
 U_{01}=\begin{pmatrix}0&-\mathrm{i}&0\\\mathrm{i}&0&0\\0&0&1\end{pmatrix}.
\end{equation}
The other pairs are obtained by relabeling the basis. Equivalently,
\begin{equation}\label{eq:qutrit-unitary-family}
 U_{ij}=-\mathrm{i}\ket i\bra j+\mathrm{i}\ket j\bra i
        +\sum_{k\neq i,j}\proj k,\qquad 0\leq i<j\leq2.
\end{equation}
These give the trit-phase channels $\Phi_{U_{ij},p_{ij}}$ with $0\leq p_{ij}\leq1$. The active block is antisymmetric; the full qutrit matrix is not, because of the spectator identity entry. This distinction matters when describing the property retained from the qubit $Y$ gate.

The two qutrit constructions preserve the unitary implementation of the respective qubit operations. They do not, however, retain the traceless generator character of those operations: each of the matrices in Eq.~\eqref{eq:qutrit-sign} has trace one, and so does $U_{ij}$. This motivates the next prescription.

\subsection{Preserving the generator structure}

The Pauli operators are Hermitian generators of \(SU(2)\). For \(SU(3)\), the diagonal and antisymmetric Gell-Mann sectors provide the corresponding phase flip and flip–phase operators. \cite{GellMann-PhysRev.125.1067,georgi1999lie,Bertlmann_2008}. The phase components are
\begin{equation}\label{eq:qutrit-diagonal-generators}
 H_1=\diag(1,-1,0),\qquad
 H_2=\frac1{\sqrt3}\diag(1,1,-2).
\end{equation}
Their channels are $\widetilde\Phi_{H_l,p_l}$ from Eq.~\eqref{eq:generator-channel}. The complementary operators and their allowed ranges are
\begin{align}
 T_{H_1}&=\diag(\sqrt{1-p_1},\sqrt{1-p_1},1),
 &0\leq p_1&\leq1,\label{eq:qutrit-complement1}\\
 T_{H_2}&=\diag\left(\sqrt{1-p_2/3},\sqrt{1-p_2/3},\sqrt{1-4p_2/3}\right),
 &0\leq p_2&\leq3/4.\label{eq:qutrit-complement2}
\end{align}
The generator entries are not unit-modulus phase factors. They become part of a trace-preserving channel only after their complementary branch is included.

For the trit-phase flip components, define
\begin{equation}\label{eq:qutrit-antisymmetric}
 A_{ij}=-\mathrm{i}\ket i\bra j+\mathrm{i}\ket j\bra i,
 \quad P_{ij}=\proj i+\proj j,\quad Q_{ij}=\id_3-P_{ij}.
\end{equation}
Here $A_{01}=\lambda_2$, $A_{02}=\lambda_5$ and $A_{12}=\lambda_7$ in the standard Gell-Mann notation. Since $A_{ij}^2=P_{ij}$, the generator channel is
\begin{equation}\label{eq:qutrit-generator-pair}
 \widetilde\Phi_{A_{ij},p_{ij}}(\rho)
   =T_{ij}\rho T_{ij}+p_{ij}A_{ij}\rho A_{ij},\qquad
 T_{ij}=\sqrt{1-p_{ij}}P_{ij}+Q_{ij},\quad 0\leq p_{ij}\leq1.
\end{equation}
The unitary embedding and this generator channel agree when restricted to the selected pair but differ on coherences joining it to the spectator level. Thus the extra qutrit level separates two extensions that coincide for a qubit. The block formulas in Appendix~\ref{app:actions} make the difference explicit.

\subsection{Extending phase factors and composing with cyclic shifts}

The diagonal entries of $Z$ are the two square roots of unity. Replacing them by the cubic roots gives another extension. Put $\omega_3=e^{2\pi\mathrm{i}/3}$ and remove a redundant global phase by fixing the first diagonal entry to one. The remaining permutations give
\begin{equation}\label{eq:qutrit-roots}
 Z_1=\diag(1,\omega_3,\omega_3^2),\qquad
 Z_2=\diag(1,\omega_3^2,\omega_3).
\end{equation}
A single choice gives $\Phi_{Z_r,p}$. Allowing both phase assignments yields
\begin{equation}\label{eq:qutrit-phase-mixture}
 \Phi_{Z,\boldsymbol q,p}(\rho)=(1-p)\rho
    +p\big(q_1Z_1\rho Z_1^\dagger+q_2Z_2\rho Z_2^\dagger\big),
 \quad q_1,q_2\geq0,\quad q_1+q_2=1.
\end{equation}
The total noise probability $p$ is distinguished from the normalized relative weights $q_r$.

The combined bit-phase operation also contains a basis exchange. On a qutrit, replace that exchange by a cyclic shift in either direction:
\begin{equation}\label{eq:qutrit-shifts}
 S_\pm\ket k=\ket{(k\pm1)\bmod3},\qquad k=0,1,2.
\end{equation}
The generalized Pauli construction and the shift-based flip-channel formulation provide these directed shifts \cite{Patera1988,gomez2024flipping}. Combining them with Eq.~\eqref{eq:qutrit-roots} gives four qutrit products,
\begin{equation}\label{eq:qutrit-products}
 Y_1=S_-Z_1,\quad Y_2=S_-Z_2,\quad
 Y_3=S_+Z_1,\quad Y_4=S_+Z_2.
\end{equation}
A channel can select one product or mix them with nonnegative weights $q_r$ satisfying $\sum_{r=1}^4q_r=1$. Its action is $(1-p)\rho+p\sum_rq_rY_r\rho Y_r^\dagger$. In $S_\pm Z_r$, the phase operation acts first, followed by the shift. These products supply the third trit-phase prescription, paired with the third phase prescription above.

\section{Extension to arbitrary qudit dimension}\label{sec:qudit}

The qutrit constructions identify the ingredients that must be extended: a selected level, a selected pair, a generator sector, or a complete assignment of primitive roots of unity. We now give their $d$-dimensional forms in the basis $\{\ket k:0\leq k\leq d-1\}$. The unitary and generator channel prescriptions remain Eqs.~\eqref{eq:unitary-channel} and \eqref{eq:generator-channel}, with the identity and operators taken in dimension $d$.

\subsection{Unitary lifts of the phase flip and trit-phase flip operations}

The direct phase flip extension and pairwise dit-phase flip extension are
\begin{align}
 D_j&=\id_d-2\proj j,&&0\leq j\leq d-1,\label{eq:selective-sign}\\
 U_{ij}&=-\mathrm{i}\ket i\bra j+\mathrm{i}\ket j\bra i
       +\sum_{k\neq i,j}\proj k,&&0\leq i<j\leq d-1.
 \label{eq:pair-unitary}
\end{align}
Both are unitary, so their channel probabilities lie in $[0,1]$. The first gives $d$ selective phase operations; the second gives one unitary embedding for each of the $d(d-1)/2$ basis pairs. These operator counts describe the construction choices, not a statement that every choice can be distinguished by every input or entanglement measure.

The phase operator acts without population transfer. The pairwise operator exchanges the addressed levels with the $\pm\mathrm{i}$ phase factors of $Y$ and leaves the other basis vectors fixed. 

\subsection{Generator-based phase flip and dit-phase flip channels}

The diagonal generators \cite{Bertlmann_2008} extend Eq.~\eqref{eq:qutrit-diagonal-generators} to
\begin{equation}\label{eq:diagonal-generator}
 H_l=\sqrt{\frac{2}{l(l+1)}}
       \left(\sum_{k=0}^{l-1}\proj k-l\proj l\right),
 \qquad 1\leq l\leq d-1.
\end{equation}
The largest squared eigenvalue is $2l/(l+1)$. The channel $\widetilde\Phi_{H_l,p_l}$ therefore has the physical range
\begin{equation}\label{eq:generator-range}
 0\leq p_l\leq\frac{l+1}{2l}.
\end{equation}
For $l=1,2,3$, this gives the bounds $1,3/4,2/3$, respectively. 

For the dit-phase extension, the antisymmetric generators \cite{Bertlmann_2008} are
\begin{equation}\label{eq:pair-generator}
 A_{ij}=-\mathrm{i}\ket i\bra j+\mathrm{i}\ket j\bra i,
 \qquad 0\leq i<j\leq d-1.
\end{equation}
Writing $P_{ij}=\proj i+\proj j$ and $Q_{ij}=\id_d-P_{ij}$ gives
\begin{equation}\label{eq:pair-channel}
 \Phi^{\mathrm{gen}}_{ij}(\rho)=T_{ij}\rho T_{ij}+p_{ij}A_{ij}\rho A_{ij},
 \qquad T_{ij}=\sqrt{1-p_{ij}}P_{ij}+Q_{ij},\quad 0\leq p_{ij}\leq1.
\end{equation}
This provides the second dit-phase flip family in any dimension, alongside the second phase flip family generated by $H_l$. The spectator part is incorporated through $Q_{ij}$, so the Kraus completeness relation holds on the full Hilbert space, not only on the addressed pair.

\subsection{Root assignments and ordered cyclic flip products}

Let $\omega_d=e^{2\pi\mathrm{i}/d}$. The $d$-dimensional extension of the phase-root prescription is
\begin{equation}\label{eq:root-operator}
 Z_\alpha=\proj0+\sum_{k=1}^{d-1}\omega_d^{\sigma_\alpha(k)}\proj k,
 \quad\sigma_\alpha\in S_{d-1},\quad\alpha=1,\ldots,(d-1)!.
\end{equation}
Here $S_{d-1}$ denotes permutations of the nontrivial root exponents. Fixing the first entry removes the global-phase redundancy in permuting all $d$ roots. For a single assignment the channel is $\Phi_{Z_\alpha,p}$; mixtures are
\begin{equation}\label{eq:phase-mixture}
 \Phi_{Z,\boldsymbol q,p}(\rho)=(1-p)\rho
      +p\sum_\alpha q_\alpha Z_\alpha\rho Z_\alpha^\dagger,
 \quad q_\alpha\geq0,\quad\sum_\alpha q_\alpha=1.
\end{equation}

The corresponding qudit cyclic shift operators \cite{gomez2024flipping} and their phase-modulated products are
\begin{equation}\label{eq:ordered-products}
 S_\pm=\sum_{k=0}^{d-1}\ket{(k\pm1)\bmod d}\bra k,
 \qquad Y_{\pm,\alpha}=S_\pm Z_\alpha.
\end{equation}
They define the third dit-phase flip family through
\begin{equation}\label{eq:flip-phase-mixture}
 \Phi_{Y,\boldsymbol q,p}(\rho)=(1-p)\rho
   +p\sum_{\epsilon\in\{-,+\},\alpha}
      q_{\epsilon,\alpha}Y_{\epsilon,\alpha}\rho Y_{\epsilon,\alpha}^\dagger,
 \quad q_{\epsilon,\alpha}\geq0,\quad\sum_{\epsilon,\alpha}q_{\epsilon,\alpha}=1.
\end{equation}
Unitarity of the products and normalization of the weights ensure completeness. Choosing a single nonzero relative weight recovers the corresponding single-operation channel. For the four qutrit products in Eq.~\eqref{eq:qutrit-products}, the weights $q_r$ correspond to $p_1,p_2,p_3,p_4$ used in the example panels.

The root-permutation prescription should not be identified with the full Weyl formalism \cite{Bertlmann_2008}. In the convention
\begin{equation}\label{eq:weyl-definition}
 W_{nm}=\sum_{k=0}^{d-1}\omega_d^{kn}\ket k\bra{(k+m)\bmod d},
 \qquad 0\leq n,m\leq d-1,
\end{equation}
the phases are fixed by successive powers of one root \cite{Bertlmann_2008,Weyl1928}. For $d=3$, Eq.~\eqref{eq:qutrit-roots} gives the nontrivial diagonal Weyl operators, and the four cyclic shift products agree with appropriate Weyl elements up to global phases. At $d=4$, however, $\diag(1,\mathrm{i},-\mathrm{i},-1)$ is a permitted phase permutation outside the diagonal Weyl sector, while $W_{20}=\diag(1,-1,1,-1)$ has repeated phases and is not a permutation of all four roots. This single example exhibits the difference that appears in the higher-dimensional extension.

\subsection{Consistency with the two-dimensional channels}

Returning to dimension two checks that the constructions extend the intended noise models. The phase ingredients reduce to
\begin{equation}\label{eq:phase-reduction}
 D_0=-Z,\quad D_1=Z,\quad H_1=Z,\quad Z_1=Z.
\end{equation}
The sign difference in $D_0$ is a global phase and has no effect on its channel. Also $H_1^2=\id_2$, so the generator complement becomes $\sqrt{1-p}\,\id_2$. All three phase prescriptions consequently give the qubit phase flip channel.

For the dit-phase flip ingredients,
\begin{equation}\label{eq:flip-phase-reduction}
 U_{01}=A_{01}=Y,\qquad S_+=S_-=X,\qquad
 S_\pm Z_1=XZ=-\mathrm{i}Y,
\end{equation}
where $X=\ket0\bra1+\ket1\bra0$. Again the global phase in the product is irrelevant. The two shift directions coincide in this limit. Thus the three dit-phase flip prescriptions reduce to the same qubit bit-phase flip channel, although they need not remain equal in higher dimensions.

\begin{table}[tb]
\centering\small
\caption{The two noise families followed through the same three extension prescriptions. Each row has the qubit limits checked in Eqs.~\eqref{eq:phase-reduction} and \eqref{eq:flip-phase-reduction}.}
\label{tab:extensions}
\begin{tabular}{p{35mm}p{50mm}p{54mm}}
\toprule
Retained prescription & Phase flip extension & Dit-phase flip extension \\
\midrule
Unitary operation & Selected-level sign $D_j$ & Two-level embedding $U_{ij}$ \\
Hermitian generator & Diagonal generator $H_l$ & Antisymmetric generator $A_{ij}$ \\
Root phases and composition & Root assignment $Z_\alpha$ & Ordered cyclic product $S_\pm Z_\alpha$ \\
\bottomrule
\end{tabular}
\end{table}

\section{Selected entanglement examples}\label{sec:entanglement}

The constructions are the main result; entanglement is used here to illustrate their action on specified inputs. We retain mixtures of maximally entangled projectors with white noise,
\begin{align}
 \rho_{23}(a)&=a\proj\phi+\frac{1-a}{6}\id_6,
 &\ket\phi&=\frac{\ket{00}+\ket{12}}{\sqrt2},\label{eq:input23}\\
 \rho_{33}(a)&=a\proj\Omega+\frac{1-a}{9}\id_9,
 &\ket\Omega&=\frac{\ket{00}+\ket{11}+\ket{22}}{\sqrt3},\label{eq:input33}
\end{align}
with $0\leq a\leq1$. The explicit formulas specify the convention: the state belongs to an isotropic state family rather than the $U\otimes U$-invariant Werner family \cite{Werner-PhysRevA.40.4277}. Related bipartite entanglement settings are discussed in Refs.~\cite{MaxEntStates-QubitQutrit,Hedemann_2022,Qutrit-Ent-99}. A channel acts locally on the qutrit of $\rho_{23}$ or on one subsystem of $\rho_{33}$.

We use the unnormalized Negativity \cite{Vidal_2002,Negativity-qudits},
\begin{equation}\label{eq:negativity}
 \mathcal N(\rho)=\frac{\lVert\rho^{T_B}\rVert_1-1}{2}
 =\sum_{\lambda_r(\rho^{T_B})<0}|\lambda_r(\rho^{T_B})|.
\end{equation}
Positive Negativity certifies entanglement. For $2\times3$ systems its vanishing is equivalent to separability, whereas this implication does not hold for general $3\times3$ states because PPT entangled states can exist \cite{Horodecki-PPT}. Equal values for selected inputs therefore neither prove equality of channels nor supply a complete separability test for two qutrits.

\subsection{Single-operation examples}

\begin{figure}[tb]
\centering
\sourcefigure{0.36\textwidth}{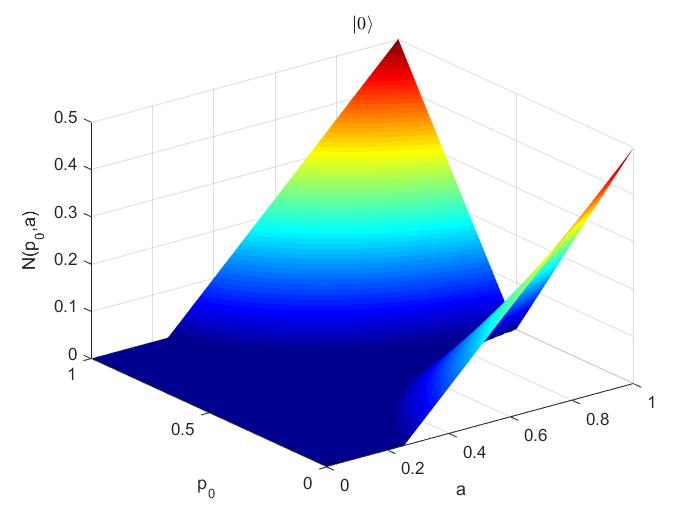}\hspace{6mm}
\sourcefigure{0.36\textwidth}{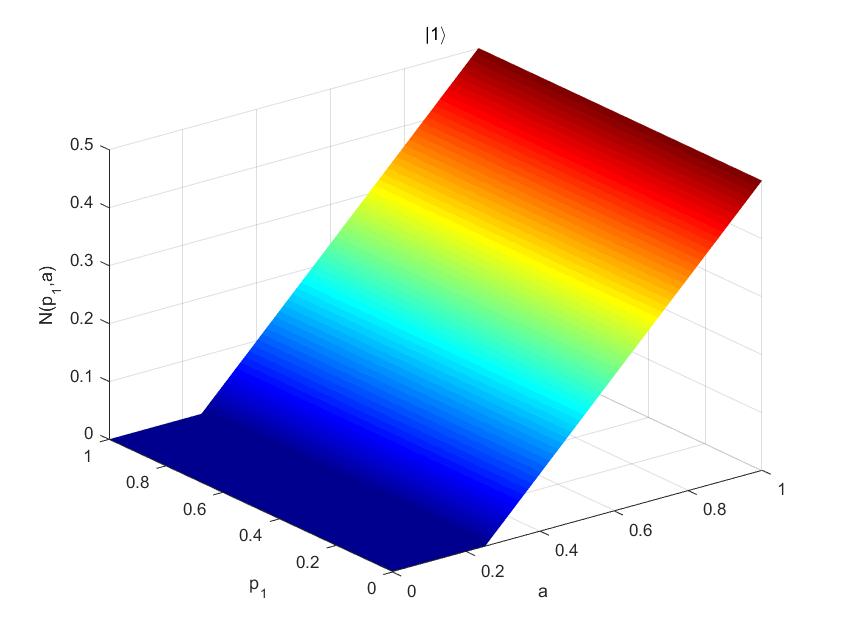}
\caption{Selective phase flip extensions on the qubit-qutrit input: Negativity against the state weight $a$ and channel probability $p_j$. The response distinguishes a sign change on an occupied level from one on the inactive level.}
\label{fig:selective}
\end{figure}

\begin{figure}[tb]
\centering
\sourcefigure{0.36\textwidth}{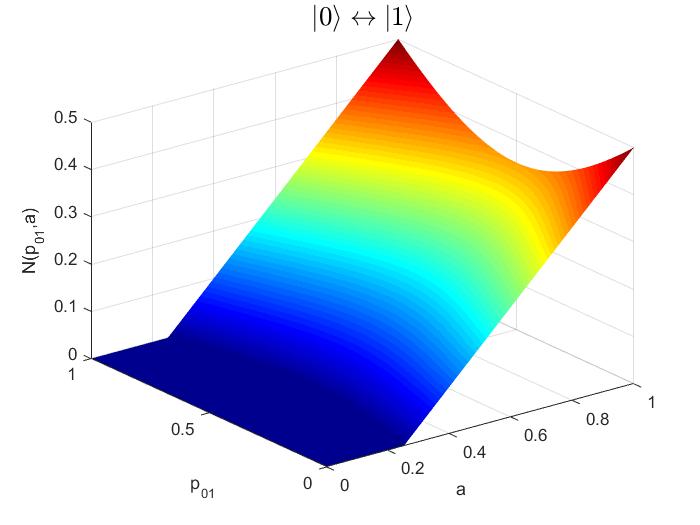}\hspace{6mm}
\sourcefigure{0.36\textwidth}{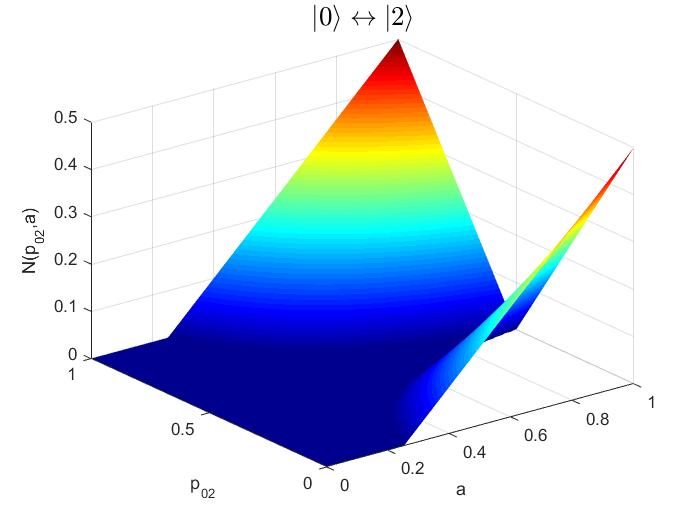}
\caption{Pairwise unitary flip--phase extensions on the qubit-qutrit input, with Negativity plotted against $a$ and $p_{ij}$ for the selected basis pairs.}
\label{fig:pair}
\end{figure}

For $\rho_{23}$, the entangled vector occupies qutrit levels 0 and 2. A sign change on level 1 leaves the entire input invariant. A sign change on level 0 or 2 instead multiplies its entangled coherence by $1-2p_j$. The resulting Negativity is
\begin{equation}\label{eq:negativity23-sign}
 \mathcal N\big((\mathcal I\otimes\Phi_{D_j,p_j})(\rho_{23})\big)
 =\max\left\{0,\frac{a|1-2p_j|}{2}-\frac{1-a}{6}\right\},\qquad j=0,2.
\end{equation}
The inactive-level result is obtained by replacing $|1-2p_j|$ with 1. Figure~\ref{fig:selective} displays the corresponding phase flip examples. The pairwise trit-phase flip examples in Fig.~\ref{fig:pair} likewise depend on whether the addressed pair lies inside the occupied sector or involves the remaining level.


For a Hermitian unitary $U$ with $U^2=\id$, the outputs at $p$ and $1-p$ differ by a local unitary and have the same Negativity. This accounts for the symmetry of the sign and pairwise-embedding examples. The generator constructions cannot be assigned the same behavior simply from their qubit limit: their complementary branch and their coherences outside the selected pair are different. Their parameter ranges must also remain those in Eqs.~\eqref{eq:qutrit-complement2} and \eqref{eq:generator-range}.

For $\rho_{33}$, all three levels occur in the entangled vector and either subsystem gives the same Negativity by exchange symmetry. Nevertheless, the larger dimension does not imply nonzero entanglement for every $a$ and every channel parameter. At $a=0$, a local channel acts on a maximally mixed product input and cannot generate entanglement. A compact selective-sign expression is given in Appendix~\ref{app:actions}; it identifies the surviving contribution without repeating a second full collection of surface plots.

\subsection{Mixed-operation examples}

\begin{figure}[tb]
\centering
\sourcefigure{0.185\textwidth}{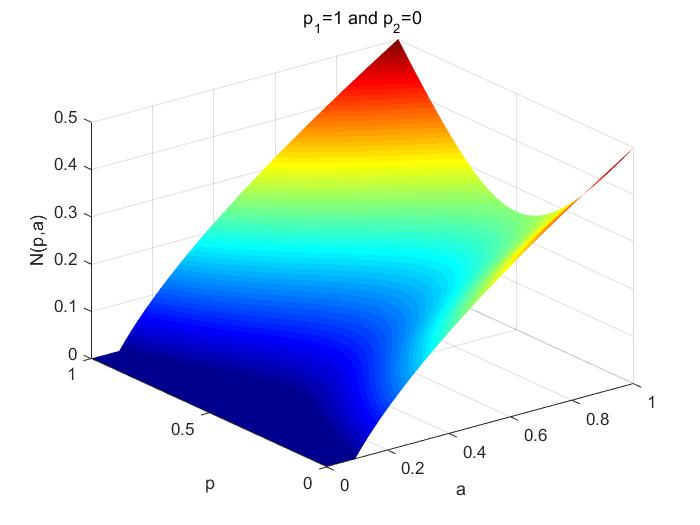}\hfill
\sourcefigure{0.185\textwidth}{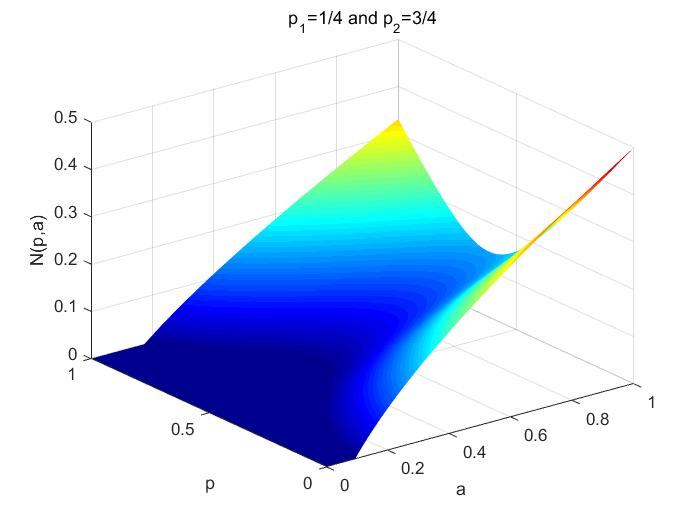}\hfill
\sourcefigure{0.185\textwidth}{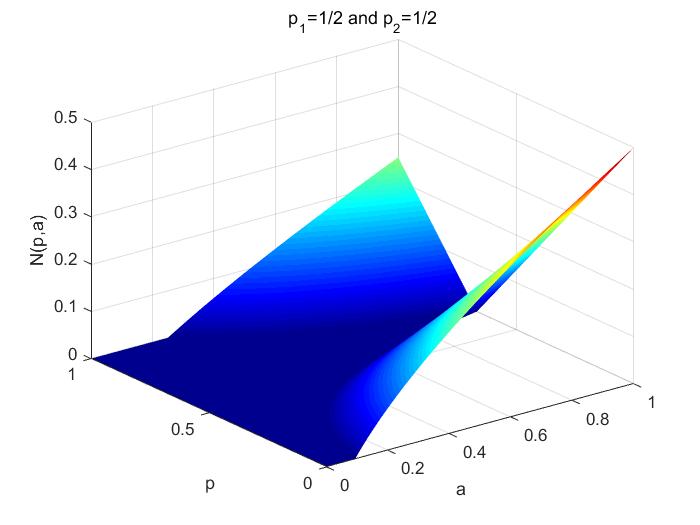}\hfill
\sourcefigure{0.185\textwidth}{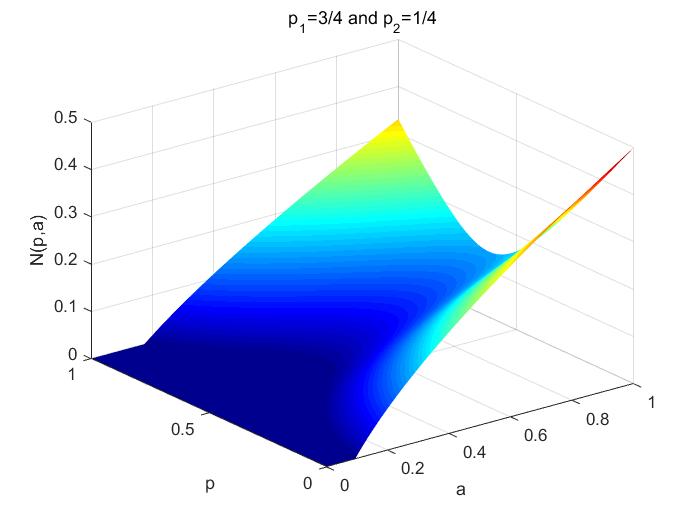}\hfill
\sourcefigure{0.185\textwidth}{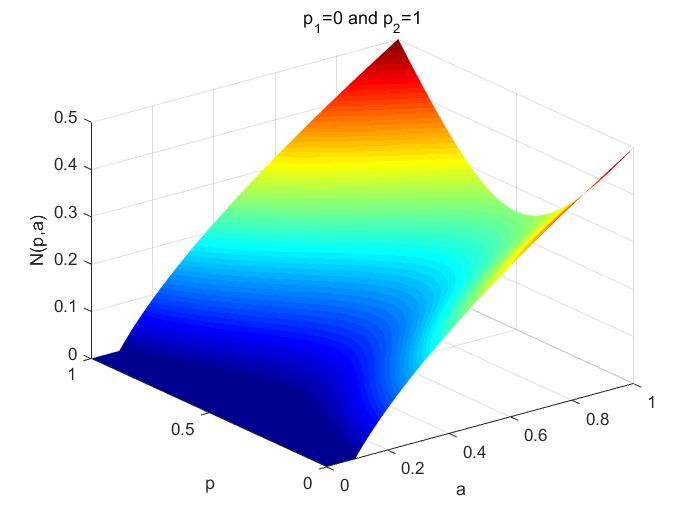}
\caption{Root-phase mixtures on the qubit-qutrit input. The weights $p_1,p_2$ in the panels are the relative weights $q_1,q_2$ in Eq.~\eqref{eq:qutrit-phase-mixture}. Their interchange leaves the coherence magnitude in Eq.~\eqref{eq:root-coherence} unchanged.}
\label{fig:phase-mixture}
\end{figure}

In a phase flip mixture, the two qutrit root assignments affect the relevant coherence through
\begin{equation}\label{eq:root-coherence}
 c_{02}=(1-p)+p(q_1\omega_3+q_2\omega_3^2),\qquad q_1+q_2=1.
\end{equation}
Replacing $|1-2p_j|$ in Eq.~\eqref{eq:negativity23-sign} by $|c_{02}|$ gives its Negativity on $\rho_{23}$. Swapping $q_1,q_2$ complex conjugates $c_{02}$ and does not change this measure. Figure~\ref{fig:phase-mixture} illustrates the weight dependence.

\begin{figure}[tb]
\centering
\sourcefigure{0.235\textwidth}{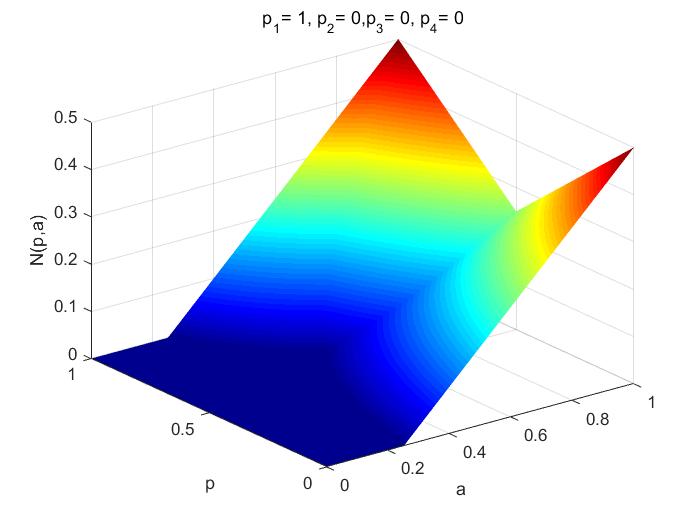}\hfill
\sourcefigure{0.235\textwidth}{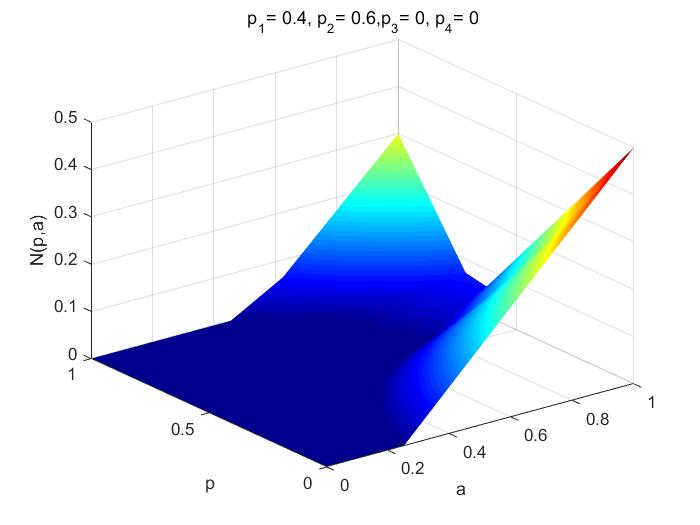}\hfill
\sourcefigure{0.235\textwidth}{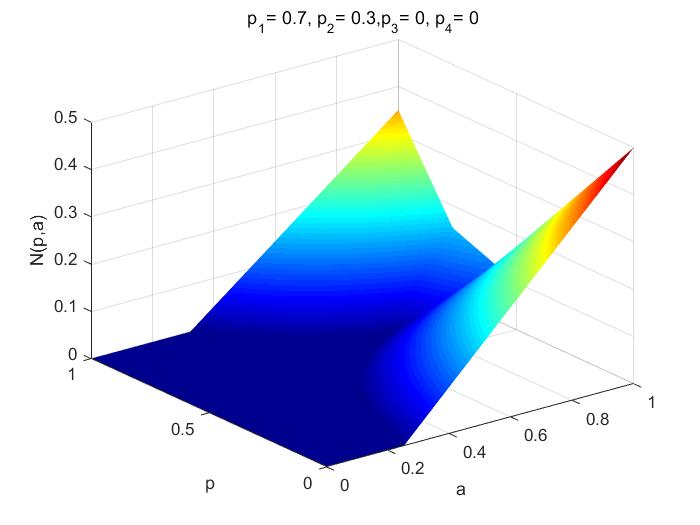}\hfill
\sourcefigure{0.235\textwidth}{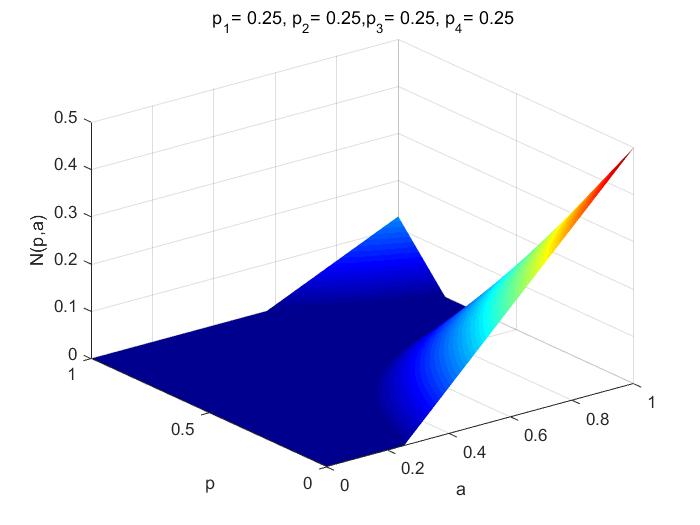}
\caption{Mixtures of the four qutrit flip--phase products in Eq.~\eqref{eq:qutrit-products}. The panel weights $p_1,p_2,p_3,p_4$ correspond to $q_1,q_2,q_3,q_4$, with their sum equal to one. The total noise probability is the separate parameter $p$.}
\label{fig:product-mixture}
\end{figure}

For the four trit-phase flip products, the single-operator examples give matching Negativity profiles on the specified input, whereas changing the relative weights changes the mixed-channel response, as illustrated in Fig.~\ref{fig:product-mixture}. This is an input-dependent observation, not an identification of the operators as equal channels. At $p=1$, a single selected unitary is a deterministic local operation and preserves entanglement. At intermediate $p$, it is still mixed with the identity; several selected operators introduce a further stochastic mixture. These cases must be distinguished when interpreting the higher-dimensional examples.

\section{Conclusions}\label{sec:conclusions}

We have formulated higher-dimensional extensions of the qubit phase flip and bit-phase flip channels through a common low-to-high-dimensional construction. The qutrit stage exposes the distinction between retaining a unitary operation, retaining a generator component, and extending the phase factors through roots of unity. Each prescription produces a phase flip family and a trit-phase flip family, whose arbitrary-dimensional operators and valid Kraus representations have been given explicitly. All six families recover the intended qubit channels when the dimension is reduced to two.

The extension is not unique because properties that coexist in a two-dimensional Pauli operation separate in a larger space. The additional levels affect the complementary Kraus branch and the coherences connecting an active subspace to its complement. Root permutations introduce further phase assignments beyond those generated by  Weyl phase operator. These distinctions are properties of the constructed models; the selected Negativity examples illustrate their consequences without asserting a universal entanglement ordering or a complete classification of channels.

\appendix
\section{Compact channel actions and analytical checks}\label{app:actions}

The operator definitions determine the action on arbitrary inputs without repeated output matrices. For a phase-modulated permutation $U=\sum_kz_k\ket{\pi(k)}\bra k$, with $|z_k|=1$, the matrix units obey
\begin{equation}\label{eq:matrix-units}
 \Phi_{U,p}(\ket k\bra l)=(1-p)\ket k\bra l
       +pz_kz_l^*\ket{\pi(k)}\bra{\pi(l)}.
\end{equation}
For a diagonal unitary, this becomes a coherence multiplier; for a diagonal generator with entries $g_k$, the complementary branch gives
\begin{align}
 [\Phi_{U,p}(\rho)]_{kl}
   &=\big((1-p)+pz_kz_l^*\big)\rho_{kl},\label{eq:diagonal-action}\\
 [\widetilde\Phi_{G,p}(\rho)]_{kl}
   &=\big(\sqrt{1-pg_k^2}\sqrt{1-pg_l^2}+pg_kg_l\big)\rho_{kl}.
 \label{eq:generator-action}
\end{align}
Both leave populations unchanged.

For the pairwise constructions, write $U_{ij}=A_{ij}+Q_{ij}$ and use the projectors of Section~\ref{sec:qudit}. The active and spectator diagonal blocks agree for the unitary and generator constructions, but the cross blocks are
\begin{align}
 P_{ij}\Phi_{U_{ij},p_{ij}}(\rho)Q_{ij}
   &=(1-p_{ij})P_{ij}\rho Q_{ij}+p_{ij}A_{ij}\rho Q_{ij},\label{eq:embedded-cross}\\
 P_{ij}\Phi^{\mathrm{gen}}_{ij}(\rho)Q_{ij}
   &=\sqrt{1-p_{ij}}P_{ij}\rho Q_{ij}.
 \label{eq:generator-cross}
\end{align}
This directly locates the difference caused by introducing levels outside the original qubit subspace.

For the two-qutrit input in Eq.~\eqref{eq:input33}, let $b=(1-a)/9$. Partial transposition after a selective sign channel gives
\begin{equation}\label{eq:negativity33-sign}
 \mathcal N\big((\mathcal I\otimes\Phi_{D_j,p_j})(\rho_{33})\big)
 =\max\{0,a/3-b\}+2\max\{0,a|1-2p_j|/3-b\}.
\end{equation}
The first term comes from the pair not addressed by the sign change. At $a=1$ and $p_j=1/2$, it gives residual Negativity $1/3$; sufficiently mixed inputs can instead have zero Negativity. Thus the result depends on the input weight as well as the channel, and is not generally a rescaled copy of the qubit-qutrit response.

\section*{Acknowledgments}
This work is supported by the National Natural Science Foundation of China (NSFC) under Grant 11761073. The authors acknowledge the assistance of generative-AI tools for figure preparation and language refinement. 
\section*{Data availability statement}
No new data were created or analyzed in this study.
\section*{Author contributions}
Yu-Xin Wu and Yuan-Hong Tao contributed substantially to drafting the manuscript. Peng-Fei Ma, Ying-Huan Zhou and Yi-Wen Liu checked the examples. All authors reviewed the manuscript. 
\section*{Competing interests}
The authors declare no competing interests.

\end{document}